\documentclass[11pt]{article}

\usepackage{amsmath, amsfonts, amssymb, amsthm,  graphicx, mathtools, enumerate, float}

\usepackage[blocks, affil-it]{authblk}
\usepackage{thmtools}
\usepackage{thm-restate}
\usepackage{mathrsfs}
\usepackage{todonotes}

\usepackage[round]{natbib}
\usepackage[CJKbookmarks=true,
            bookmarksnumbered=true,  
			bookmarksopen=true,
			colorlinks=true,
			citecolor=blue,
			linkcolor=blue,
			anchorcolor=red,
			urlcolor=blue]{hyperref}
\usepackage{hyperref}

\usepackage[dvipsnames]{xcolor}

\usepackage[normalem]{ulem}
\newcommand{\mysout}{%
  \bgroup
  \markoverwith{\textcolor{brown}{\rule[0.5ex]{2pt}{0.4pt}}}%
  \ULon
}

\usepackage[letterpaper, left=1.2truein, right=1.2truein, top = 1.2truein, bottom = 1.2truein]{geometry}
\usepackage[ruled, vlined, lined, commentsnumbered]{algorithm2e}

\usepackage{prettyref,soul}
\usepackage[font=small,labelfont=it]{caption}

\newtheorem{lemma}{Lemma}[section]
\newtheorem{proposition}{Proposition}[section]
\newtheorem{thm}{Theorem}[section]
\newtheorem{definition}{Definition}[section]

\newtheorem{corollary}{Corollary}[section]
\newtheorem{remark}{Remark}[section]

\newrefformat{eq}{(\ref{#1})}
\newrefformat{chap}{Chapter~\ref{#1}}
\newrefformat{sec}{Section~\ref{#1}}
\newrefformat{algo}{Algorithm~\ref{#1}}
\newrefformat{fig}{Fig.~\ref{#1}}
\newrefformat{tab}{Table~\ref{#1}}
\newrefformat{rmk}{Remark~\ref{#1}}
\newrefformat{clm}{Claim~\ref{#1}}
\newrefformat{def}{Definition~\ref{#1}}
\newrefformat{cor}{Corollary~\ref{#1}}
\newrefformat{lmm}{Lemma~\ref{#1}}
\newrefformat{lemma}{Lemma~\ref{#1}}
\newrefformat{prop}{Proposition~\ref{#1}}
\newrefformat{app}{Appendix~\ref{#1}}
\newrefformat{ex}{Example~\ref{#1}}
\newrefformat{exer}{Exercise~\ref{#1}}
\newrefformat{soln}{Solution~\ref{#1}}
\newrefformat{cond}{Condition~\ref{#1}}

\renewcommand\P{\mathbb{P}}
\newcommand\E{\mathbb{E}}

\newcommand{\FDP}{\text{FDP}}
\newcommand{\FDR}{\text{FDR}}
\newcommand{\bFDR}{\textnormal{bFDR}}

\newcommand{\clar}{\textnormal{clar}}

\newcommand{\lfdr}{\textnormal{lfdr}}

\newcommand{\iid}{\textnormal{iid}}

\renewcommand{\th}{\textnormal{th}}

\title{Controlling the bFDR in a Two-Groups Model with an Unknown Symmetric Null}

\author[1]{Daniel Xiang}
\author[2]{Asaf Weinstein}
\affil[1]{University of Chicago}
\affil[2]{The Hebrew University of Jerusalem} 

\begin{document}
\maketitle

\begin{abstract}
The false discovery rate (FDR) is an extremely popular type I error criterion in multiple testing problems, 
but because it averages over all selections, those near the cutoff are generally less reliable than the nominal level $q$ suggests. 
This deficiency is remedied by targeting instead the {\em boundary} false discovery rate \citep[bFDR,][]{xiang2026frequentist, soloff2024edge}, the probability that the least promising selection is false. 
Under an independent~two-groups model for $p$-values with exact uniform null density and a decreasing non-null density, bFDR coincides with the expected maximum of the {\em local} false discovery rate among rejections and is controlled by the procedure of \citet{soloff2024edge}.
Motivated by the symmetry of null statistics in the {knockoffs} framework, we consider  controlling bFDR in an independent two-groups model where the null distribution is {\em unknown} and assumed only to be symmetric about zero. 
We propose a procedure that, similarly to the SeqStep$+$ filter of \citet{barber2015controlling}, uses only the signs of the statistics (ordered by magnitude) to pick the cutoff, but controls the bFDR, instead of FDR, in finite samples under a monotonicity assumption. 
\end{abstract}

\section{Introduction}
\label{sec:intro}

In multiple hypothesis testing, the false discovery rate (FDR) has become one of the most widely used criteria for measuring type I error of a procedure. 
The FDR of a testing procedure is defined as the expected proportion of false rejections among all rejections, where this fraction is set to zero if no rejections are made. 
In contrast to the false {\em positive} rate, which is the probability that a uniformly 
chosen hypothesis {\em among the true nulls} is rejected, 
the FDR is the probability that a hypothesis chosen uniformly at random  {\em among the rejected hypotheses} is a true null, capturing an error rate directly relevant to assessing the reliability of the reported discoveries.

Nevertheless, providing a guarantee {on average} over all rejections by controlling the FDR offers
limited reassurance regarding the quality of individual rejections, since it allows strong rejections
to buy credit for much weaker ones made near the cutoff.
In fact, because procedures designed to control $\FDR\leq q$ usually  sort the hypotheses from most to least promising, 
rejections close to the threshold are generally less reliable, their chance of being false rejections potentially far exceeding $q$. To address this deficiency, \citet{xiang2026frequentist, soloff2024edge} proposed controlling instead the {\em boundary false discovery rate} (bFDR), defined  
for a procedure that rejects for large values of some test statistic as the probability that its weakest rejection---the one with smallest test statistic---is associated with a true null hypothesis.

The bFDR is a `local' notion of FDR that is perfectly meaningful in frequentist settings because the index of the last rejection is random.
Under an independent two-groups (Bayesian) model, the bFDR has a particularly transparent interpretation through a connection to the {\em local} false discovery rate \citep[][]{efron2001empirical}: 
in this case, the bFDR is the expected lfdr of the last rejection, 
and thus directly measures the reliability of that individual discovery. 
In the setup of \citet{soloff2024edge}, the observations are $p$-values from a two-groups model, 
$H_i \sim \operatorname{Bernoulli}\left(1-\pi_0\right), \  p_i \mid H_i=0 \sim f_0$, and  $p_i \mid H_i=1 \sim f_1$, where $H_i=0$ indicates a null hypothesis and $H_i=1$ a non-null. 
They proposed the {\em support-line} (SL) procedure, which chooses a cutoff on the sorted $p$-values and controls the bFDR under independence when $f_0$ is the uniform density on $[0,1]$.

In the current paper we address bFDR control in a two-groups model with weaker assumptions on the null distribution. Rather than assuming a known null probability density,\footnote{This is equivalent to assuming the $p$-values are exactly $U[0,1]$ variables.} 
we work with test statistics whose null distribution is unknown and {\em only assumed to be symmetric} about zero. 
Thus, using $W_j$ to denote the observed statistics,
we assume 
\begin{align}
\label{eq:two-groups-model}
    H_j &\sim \text{Bernoulli}(1-\pi_0), \qquad W_j \mid H_j \sim \begin{cases}
        f_0 \hspace{1em} &\text{if } H_j = 0 \\
        f_1 &\text{if } H_j = 1,
    \end{cases}
\end{align}
independently for $j=1,\dots,p$, where $f_0$ is a symmetric density about zero but otherwise unknown, 
and $\pi_0, f_1$ are unknown. 
Our inspiration for studying this model comes from the knockoffs framework of \cite{barber2015controlling} for controlled variable selection in regression problems. 
By introducing fake control variables, their  method generates for each predictor a `contrast' statistic $W_j$, so that a large positive value is intended to provide evidence that predictor $j$ is relevant to the response. 
The knockoffs framework leaves the particular choices determining this $W$-statistic (and hence its distribution) to the analyst, relying on the fake controls to ensure that, given the magnitudes $|W_1|,\dots,|W_p|$ and the signs of non-null statistics, the signs of the null statistics are i.i.d.~fair coin tosses. 
This property motivates our setup, especially the modeling of $f_0$ as symmetric but unknown. 

Under the two-groups model \eqref{eq:two-groups-model}, applying the SeqStep$+$ procedure\footnote{Throughout, when referring to SeqStep$+$ we actually mean {\em Selective} SeqStep$+$.} of \citet{barber2015controlling}  to the signs of the $W_j$ after ordering them by magnitude, controls $\FDR\leq q$. 
The current work seeks a `local' alternative for SeqStep$+$, aimed at controlling the bFDR instead of FDR. 
Before proceeding, we remark that a natural route for extension would seem to be to apply SL to the `one-bit' $p$-values $p_j = 1-1/2 \cdot 1\{W_j > 0\}$. 
However, the SL procedure only makes a non-zero number of rejections when the Simes procedure rejects the global null; this never happens here if $q<1/2$, since no $p$-value is smaller than $1/2$ (while the Simes thresholds are all $\leq q$). 
A naive application of the SL procedure therefore makes no rejections at the levels of $q$ used in practice. 
The same obstacle arises with applying Benjamini-Hochberg (BH) in the FDR control problem, and is resolved by using  SeqStep$+$ instead.

To explain our contribution and the `local' nature of the theoretical guarantee that it comes with, recall that,  
under \eqref{eq:two-groups-model}, the {\em local false discovery rate} (lfdr) is defined as 
\begin{align*}
     \lfdr(w)=\P(H_j=0\mid W_j=w) = \frac{\pi_0 f_0(w)}{f(w)},
\end{align*}
where $f(w) = \pi_0 f_0(w) + (1-\pi_0) f_1(w)$ is the marginal density. 
Null symmetry does not identify the parameters $(\pi_0,f_0,f_1)$, so the lfdr function is not identifiable from the marginal density either. A milder form of this issue arises also when $f_0$ is known: in the $p$-value setting where $f_0\equiv 1$ on $[0,1]$, the null proportion $\pi_0$ is still not identified, and the SL procedure works with the identifiable upper bound $f_0/f=1/f$. With $f_0$ unknown, this upper bound is not identifiable without further assumptions on $f_0$ beyond symmetry.
Still, as observed in \cite{xiang2026estimating}, one can always bound
\begin{align}
\label{eq:clar-lfdr}
    \lfdr(w) = \frac{\pi_0 f_0(w)}{f(w)} = \frac{\pi_0 f_0(-w)}{f(w)} \leq \frac{f(-w)}{f(w)}, 
\end{align}
which suggests using the last expression, the {\em complement of the local activity rate} (clar),\footnote{The name ``$\clar$'' follows the convention in the paper by \cite{xiang2026estimating}, which adopts the ``activity'' terminology from the signal detection literature as in, e.g. \cite{mccullagh2018statistical}.} 
$$
\clar(w):=\frac{f(-w)}{f(w)}, 
$$
as an identifiable surrogate (upper bound) for the lfdr. 
The upper bound \eqref{eq:clar-lfdr} is useful when the distribution of $W_j$ is concentrated on positive values under the alternative hypothesis, which again aligns with the goal in constructing the $W$-statistics under the knockoffs framework. 
In light of the above, a procedure that controls the $\lfdr$ under every parameterization \eqref{eq:two-groups-model} consistent with $f$ must, in fact, control the $\clar$, 
and we propose to achieve this with a new procedure that we call {\em local-SeqStep$+$}. 
To describe the procedure, it is convenient to first relabel the statistics $W_j$ so that $|W_1| \geq \dots \geq |W_p|$; this is without loss of generality because the properties of the signs used here hold conditionally on the magnitudes, which determine the ordering. With this convention, our procedure {\em selects variable $j$ only if the original SeqStep$+$ procedure selects it when run on every tail of the sequence $|W_1| \geq \dots \geq |W_p|$ that contains $|W_j|$}. 
In other words, a variable is selected only if SeqStep$+$ would select it even after any prefix of the ordered sequence, ending before its own statistic, were set aside.

Under the two-groups model \eqref{eq:two-groups-model} and an additional monotonicity condition, the {local-SeqStep$+$} procedure run at level $q$, where $q^{-1}$ is a positive integer, guarantees that 
\begin{align}
\label{eq:bfdr-control-intro}
    \bFDR = \E[\lfdr(W_R) \cdot 1\{R>0\}] \leq \E[\clar(W_R) \cdot 1\{R>0\}] \leq q, 
\end{align}
where $R$ is the rank of the last selection\footnote{We use the convention $R:=0$ when nothing is selected.} and $W_R$ the corresponding statistic. 
The first inequality holds because clar upper bounds the lfdr, by \eqref{eq:clar-lfdr}. 
The additional monotonicity condition, allowing us to establish the second inequality in \eqref{eq:bfdr-control-intro}, is: 
\begin{quote}
the probability that $W_k$ is negative, given the sorted absolute values, is non-decreasing in its rank~$k$. 
\end{quote}
This condition says that statistics larger in absolute value are more likely to be positive. 
The odds that the $W$-statistic at rank $k$ is negative are equal to $\clar(|W_k|)$, so the condition above holds whenever $\clar$ is non-increasing; 
this is stated formally in Proposition \ref{prop:indep-signs} (Section \ref{subsec:setup}). 
The monotone $\clar$ assumption is analogous to the assumption in \cite{soloff2024edge} that the $\lfdr$ is non-decreasing in the $p$-value, 
although the two assumptions play different roles, as discussed in Section \ref{sec:discussion}.

\begin{figure}[t]
    \centering
    \includegraphics[width=0.8\linewidth]{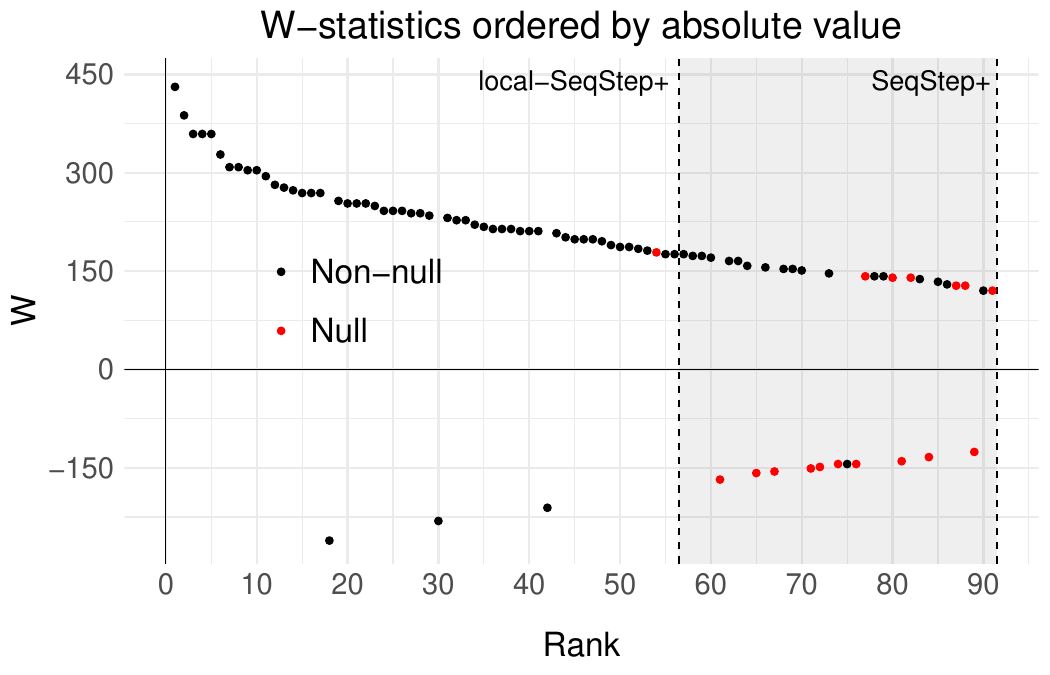}
    \caption{The SeqStep$+$ filter makes 77 selections, 7 of which are null. The local-SeqStep$+$ filter makes 53 selections, with 1 false selection. The simulation uses the lasso signed max (LSM) importance statistic, and runs both filters at level $q=0.2$, with $n=2000$ cases, $p=800$ predictors, and $80$ non-null coefficients. }
    \label{fig:free-rider-sim}
\end{figure}

We conclude the introduction by returning to the genuine knockoffs setting, which motivates our investigation.  
In this case the null status $H_j$ of each variable is fixed, so the theoretical result \eqref{eq:bfdr-control-intro} does not apply directly, but we can examine empirical results. 
In the example of Figure \ref{fig:free-rider-sim}, data are simulated from a Gaussian linear model with unit noise variance and non-null coefficients equal to $4.5/\sqrt{n}$; 
the rows of $X$ were drawn once from a normal distribution with covariance matrix $\Sigma_{jk}=0.25^{|k-j|}$. 
The figure illustrates the ``free-riding'' issue described earlier. A run of positive signs among the largest $W$-statistics allows the standard knockoff filter (SeqStep$+$) to make several low-quality rejections near the threshold: while only 7 of the 77 total selections are null, 5 of them are among the last~10. 
With the intention of removing the low-quality rejections near 
the threshold, we applied the proposed local-SeqStep$+$ procedure as an alternative; this resulted in $53$ selected variables, one of which was a true null. The $24$ variables no longer selected include 6 of the 7 false selections made by SeqStep$+$, so the method works as intended in this example.

\section{Main result}
\label{sec:main}

\subsection{Setup}
\label{subsec:setup}

We work in the two-groups model of Section \ref{sec:intro} where $W_j\stackrel{\iid}{\sim} f = \pi_0 f_0 + (1-\pi_0) f_1$, with the additional assumption that $f$ is positive everywhere. 
We denote by $[k]$ the index of the statistic with the $k^{\th}$ largest magnitude (i.e.~its antirank), so that $|W_{[1]}| \geq \dots \geq |W_{[p]}|$. We write $|W|_{(k)} := |W_{[k]}|$ for the ordered magnitudes and $b_k :=~1\{W_{[k]} < 0\}$, and $H_{[k]}$ is the null indicator of the variable at rank $k$.
\begin{proposition}
\label{prop:indep-signs}
    Conditionally on the ordered magnitudes $|W|_{(1)}, \dots, |W|_{(p)}$, the indicators $b_1,\dots,b_p$ are independent, with 
    \begin{align*}
    \frac{\P(b_k = 1 \mid |W|_{(1)},\dots,|W|_{(p)})}{\P(b_k = 0 \mid |W|_{(1)},\dots,|W|_{(p)})} = \clar(|W|_{(k)}), \hspace{1em} \text{for }k=1,\dots,p.
    \end{align*}
\end{proposition}
Proposition \ref{prop:indep-signs}, proved in Appendix \ref{sec:proofs}, implies that when $\clar$ is non-increasing, the conditional probability that $b_k=1$ given the order statistics of the magnitudes is non-decreasing in $k$. In other words, within the two-groups model of Section \ref{sec:intro}, the monotonicity condition displayed below \eqref{eq:bfdr-control-intro} holds when $\clar$ is non-increasing.

\subsection{Local-SeqStep$+$ filter}
\label{sec:procedure}

Throughout, we refer to the rank of a variable as the position of its statistic in the ordering $|W|_{(1)}\geq \dots \geq |W|_{(p)}$.
For $\ell\leq k \in \{1,\dots,p\}$, let 
\[
N(\ell,k) = \sum_{i=\ell}^k b_i, \quad\qquad P(\ell,k) = (k-\ell+1)-N(\ell,k),
\]
count the negative and positive $W$-statistics among those ranked between $\ell$ and $k$ (inclusive), and denote $P_k := P(1,k)$ and $N_k := N(1,k)$. 
Also, write  
\begin{align*}
    \widehat{\FDP}(\ell,k) = \frac{1+N(\ell,k)}{P(\ell,k)},
\end{align*}
with the convention $\widehat{\FDP}(\ell,k)=\infty$ when the denominator is zero. Now consider running the standard SeqStep$+$ filter on the tail $|W|_{(\ell)},\dots,|W|_{(p)}$, i.e., we compute
\begin{align*}
    T_\ell = \max\{k \geq \ell: \widehat{\FDP}(\ell,k) \leq q\}, 
\end{align*}
using the convention $T_\ell = \ell-1$ if there is no such $k$, and then select variables with positive $W$-statistics among ranks $\ell,\dots,T_\ell$. Note the case $\ell=1$ corresponds to the usual SeqStep$+$ filter.
\begin{definition}[local-SeqStep$+$ filter]
    \label{def:local-filter}
    The local-SeqStep$+$ filter selects the variable whose $W$-statistic is at rank $r$ if $b_r=0$ and $T_\ell \geq r$ for every $\ell =1,\dots,r$. Equivalently, with    
    \begin{align}
    \label{def:tails}
        R := \max \big\{r \in \{0,1,\dots,p\}: \; T_\ell \geq r \text{ for all }\ell=1,\dots,r\big\}, 
    \end{align}
    the local-SeqStep$+$ filter selects all variables with positive $W$-statistics among ranks $1,\dots,R$, making no selections when $R=0$.
\end{definition}
\begin{figure}[h]
    \centering
    \includegraphics[width=0.8\linewidth]{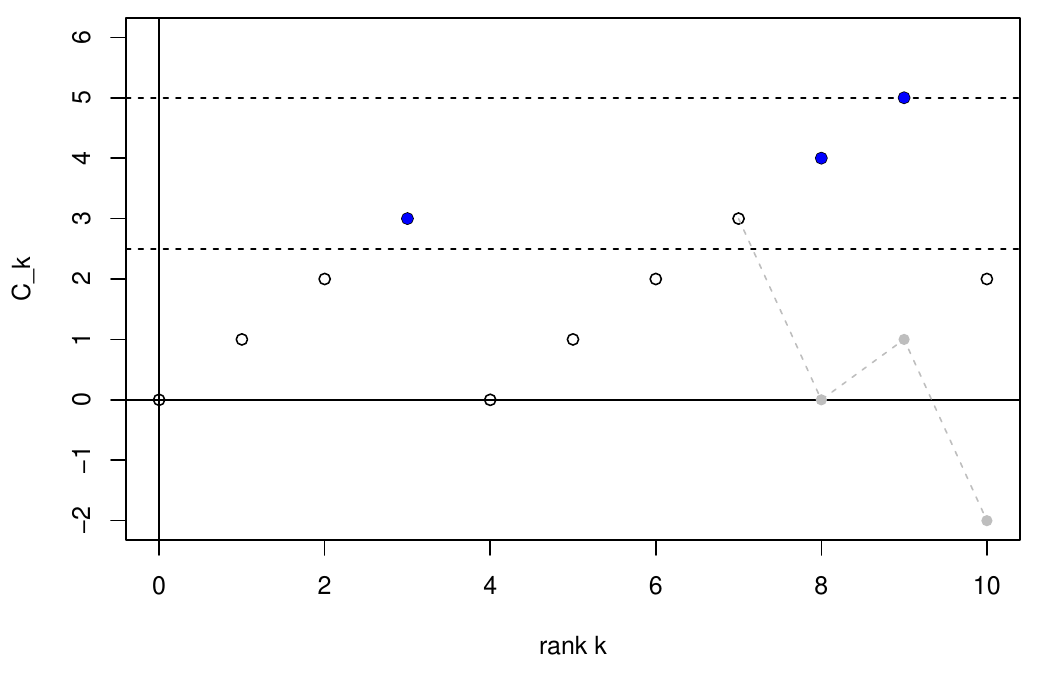}
    \caption{The count process $C_k$ for the example in Section \ref{sec:procedure} with $q^{-1}=3$. The upper dashed line is at the maximum $M=5$, and the lower one is just above $M-q^{-1}=2$, so the points above it are those strictly within $q^{-1}$ of the maximum. The blue dots indicate the strict running maxima occurring at indices $U(b) = \{3,8,9\}$, whose minimum element is the first entry into this region, $R=3$. The gray path is the count process of $b^{(8)}$ from rank 8 onward. 
    } 
    \label{fig:count-process}
\end{figure}

Next, we turn to a characterization of the local-SeqStep$+$ filter that enables a simple implementation of the procedure and proof of its guarantee. 
Define the count process and its maximum, 
\begin{align}
\label{def:count-process}
    C_k := P_k-q^{-1} N_k, \qquad M := \max_{0\leq k \leq p} C_k,
\end{align}
for $k=1,\dots,p$, with $C_0 := 0$. The rank $R$ of the last selection of the local-SeqStep$+$ filter is the first time 
$(C_k)$ steps strictly within $q^{-1}$ of its maximum.
This result is recorded in Lemma \ref{lem:first-entry} below and proved in Appendix~\ref{sec:proofs}.
\begin{lemma}
\label{lem:first-entry}
    Let $R$ be defined as in \eqref{def:tails} and $(C_k),M$ as in \eqref{def:count-process}. Then
    \begin{align}
    \label{def:first-entry}
        R = \min\{k \geq 0: C_k > M - q^{-1}\},
    \end{align}
    and $b_R=0$ whenever $R>0$. Furthermore, for all $r \leq R$, we have $T_{\ell} \geq r$ for all $\ell=1,\dots,r$.
\end{lemma}

Figure \ref{fig:count-process} illustrates the characterization for a small example with $p=10$ hypotheses, tuning parameter $q=1/3$, and sign indicator sequence $(b_1,\dots,b_{10})=(0,0,0,1,0,0,0,0,0,1)$, whose count process values are $(C_1,\dots,C_{10})=(1,2,3,0,1,2,3,4,5,2)$. By Lemma \ref{lem:first-entry}, the local-SeqStep$+$ filter selects 3 variables, since the first time $C_k$ exceeds $M-1/q=5-3=2$ happens at $k=3$, and all 3 of the top ranked $W$-statistics are positive.

Figure \ref{fig:count-process} also shows that the first-entry rank \eqref{def:first-entry} is one of three strict running maxima within $q^{-1}=3$ of the overall maximum (highlighted in blue). These points play an important role in the proof of Theorem \ref{thm-clar-control}, so we define notation for this set formally here. By Lemma~\ref{lem:first-entry}, $\{R>0\}=\{M\geq q^{-1}\}$. On this event, denote
\begin{align}
\label{def:peak-set}
    U(b):= \{i\in \{1,\dots,p\}: C_i > M-q^{-1} \text{ and } C_i > C_j \text{ for all }j<i\}.
\end{align}

\subsection{Boundary guarantee}
\label{sec:main-result}

Our main result is stated and proved below. 

\begin{thm}
\label{thm-clar-control}
    Let $b_1,\dots,b_p\in \{0,1\}$ be independent Bernoulli variables with success probabilities $a_k = \P(b_k=1)$, where $0 \leq a_1 \leq \dots \leq a_p < 1$, and let $R$ be as in Definition \ref{def:local-filter}. 
    If $q^{-1}=m$ for some integer $m>0$, then
    \begin{align*}
        \E\Big[\frac{a_R}{1-a_R} \cdot 1\{R>0\} \Big] \leq q.
    \end{align*}
\end{thm}

\begin{proof}[Proof]
    Recall the process $(C_k)$ and its maximum $M$, defined in \eqref{def:count-process}, and the set of indices of strict running maxima of that process strictly within $m$ of its overall maximum, defined in~\eqref{def:peak-set}.
    When $M\geq m$, we have 
    $|U(b)|=m$, $b_i=0$ for every $i \in U(b)$, and the smallest element of $U(b)$ is $R$. These properties can be read from Figure \ref{fig:count-process} and are stated formally in Lemma \ref{lem:peak-lemma} (Appendix \ref{sec:proofs}). 
    By monotonicity,
    \begin{align}
    \label{ineq:fe-average}
        \frac{a_R}{1-a_R} \cdot 1\{R>0\} \leq \frac{1}{m} \sum_{i \in U(b)} \frac{a_i}{1-a_i} \cdot 1\{M \geq m\}.
    \end{align}
    For $i \in U(b)$, let $b^{(i)}$ denote the sequence $b$ with its $i^{\th}$ coordinate changed from 0 to 1. Since $b_1,\dots,b_p$ are independent, $\frac{a_i}{1-a_i} \P(\{b\}) = \P(\{b^{(i)}\})$. Recalling $q=m^{-1}$, and taking expectation on both sides of the above inequality gives:
    \begin{align*}
        \E\Big[\frac{a_R}{1-a_R} \cdot 1\{R>0\} \Big] \leq q \sum_{b : M\geq m} \P(\{b\}) \sum_{i \in U(b)} \frac{a_i}{1-a_i} = q \sum_{b : M\geq m} \sum_{i \in U(b)} \P(\{b^{(i)}\}).
    \end{align*}
    It now suffices to show that the sequences $b^{(i)}$ in the sum are distinct, so that their probabilities sum to at most 1. To see this, note the count process of $b^{(i)}$ attains its maximum for the last time at $i-1$ (Part (iv) of Lemma \ref{lem:peak-lemma}; see the gray path in Figure \ref{fig:count-process} at $i=8$). Hence $i$ can be read from $b^{(i)}$ as one more than its last maximizer, and $b$ is recovered by setting the $i^{\th}$ coordinate of $b^{(i)}$ back to 0. The map $(b,i) \mapsto b^{(i)}$ is therefore injective, completing the proof.

\end{proof}

\begin{remark}
\label{rem:counter-example}
    The conclusion of Theorem \ref{thm-clar-control} may not hold without monotonicity of the sign probabilities. For example, for $p=2$ hypotheses with any $a_1 \in (1/2,1)$, $a_2=0$, and $q=1/2$, the number of rejections $R$ is either zero \textnormal{($b_1=1$)} or one \textnormal{($b_1=0$)}, with $\P(R=1)=1-a_1$, and
\begin{align*}
    \E\Big[ \frac{a_R}{1-a_R} \; 1\{R>0\} \Big] = (1-a_1) \cdot \frac{a_1}{1-a_1} = a_1 > \frac{1}{2}=q.
\end{align*}
\end{remark}

\begin{remark}
\label{rem:monotonicity}
    Monotonicity enters only in the first step \eqref{ineq:fe-average} in the proof of Theorem \ref{thm-clar-control}. Without this assumption, the argument shows that the {\em average} odds among the elements in $U(b)$ are bounded in expectation by $q$; equivalently, a cutoff drawn uniformly at random from this set satisfies the bound.
    A randomized cutoff of this kind is proposed in concurrent work by \cite{soloff2026randomized}, and coincides with this one when $1/q$ is an integer (see Section \ref{sec:discussion}).
    However, the set of selections then depends on a random seed. For integer $1/q$, the first and last candidate cutoffs always differ by at least $1/q-1$ selections. Furthermore, if a negative sign falls between two consecutive candidates in $U(b)$, those two differ by at least $1/q+1$ selections, since the count process $C_k$ must regain $1/q$ before setting a new maximum.
    For example, if $q=1/2$ and we must select from $p=22$ variables, having observed the sign sequence:
    \begin{align*}
        b &= (0,0,0,1,0,0,1,0,0,1,0,0,1,0,0,1,0,0,1,0,0,0) \\
        C &= (1,2,3,1,2,3,1,2,3,1,2,3,1,2,3,1,2,3,1,2,3,4),
    \end{align*}
    then the randomized procedure picks between selecting $3$ versus $16$ variables, each with probability one half.
    We view this as an unappealing feature of the randomized procedure, because a researcher may worry about leaving that choice to a coin toss independent of the data. 
\end{remark}

For a selection rule whose last selection is at rank $\hat{k}$, where $\hat{k}=0$ if nothing is selected, the boundary false discovery rate is the probability that this selection is null,
\begin{align*}
    \bFDR(\hat{k}) := \P\big( H_{[\hat{k}]}=0 , \; \hat{k}>0 \big),
\end{align*}
where $H_{[k]}$ denotes the null hypothesis indicator for the variable at rank~$k$.\footnote{We use the convention $H_{[0]}:=1$.} 
As a consequence of Theorem \ref{thm-clar-control}, the bFDR of the local-SeqStep$+$ procedure is controlled in the two-groups model with monotone clar. 
This is stated in the following corollary, whose proof appears in Appendix \ref{sec:proofs}.
\begin{corollary}
    \label{cor:two-groups}
    In the two-groups model of Section \ref{sec:intro}, suppose $\clar$ is a non-increasing function over $w \in [0,\infty)$ and $q^{-1}$ is a positive integer. Then the local-SeqStep$+$ filter  satisfies
    \begin{align}
    \label{eq:conditional-clar-control}
        \E\big[ \clar(|W|_{(R)})\cdot 1\{R>0\} \mid |W|_{(1)},\dots,|W|_{(p)} \big] \leq q
    \end{align}
    almost surely. 
    Consequently, we have
    \begin{align}
    \label{eq:bfdr-control}
        \bFDR(R) = \E\big[ \lfdr(|W|_{(R)}) \cdot 1\{R>0\} \big] \leq \E\big[ \clar(|W|_{(R)}) \cdot 1\{R>0\} \big] \leq q.
    \end{align}
\end{corollary}

\section{Discussion}
\label{sec:discussion}

In this paper, we proposed a (deterministic) procedure for finite-sample bFDR control in an independent two-groups model with unknown but symmetric null. 
We assumed that $\clar$ is non-increasing in the magnitude of the statistic, which is analogous to an assumption made by \cite{soloff2024edge} that lfdr is non-decreasing in the $p$-value. In their setting, however, monotonicity was used only to interpret the bFDR as the expected maximum lfdr among the rejections: without this assumption, SL still controls bFDR under independence with Uniform$[0,1]$ distributed nulls. In the current setting, monotonicity cannot be dropped, or else the guarantee \eqref{eq:bfdr-control-intro} of the local-SeqStep$+$ procedure may not hold (see Remark~\ref{rem:counter-example}).

While working on this manuscript, the authors became aware of 
concurrent work by \cite{soloff2026randomized}, who proposes a {\em randomized} procedure closely related to local-SeqStep$+$, and shows it controls the bFDR in more generality than the independent two-groups model studied here. This includes the two-groups setting without the monotonicity assumption, and the genuine knockoffs setting, where independence between the signs of non-nulls may not hold.
If $1/q=m$ is a positive integer, the randomized cutoff $\widetilde{R}$ depends on 
the sign-bits $b \in \{0,1\}^p$ and can be understood in the current setting as follows.
Conditionally on $b$, if $M <~q^{-1}$, then $\widetilde{R}:=0$ and nothing gets selected. Otherwise, if $M \geq q^{-1}$, then the cutoff $\widetilde{R}$ is drawn uniformly at random from the set $U(b)$, defined in \eqref{def:peak-set}. The right hand side of \eqref{ineq:fe-average} can then be interpreted as an expectation of the odds at the randomized cutoff,
\begin{align*}
    \frac{1}{m}\sum_{i \in U(b)} \frac{a_i}{1-a_i} = \E\Big[ \frac{a_{\widetilde{R}}}{1-a_{\widetilde{R}}} \mid b \Big],
\end{align*}
on the event $\{M \geq m\}$, and thus the rest of the proof of Theorem \ref{thm-clar-control} shows that the expected odds at the randomized cutoff are at most $q$, without monotonicity. 
This interpretation occurred to us after a private communication with J.~Soloff; see also \cite{soloff2026randomized}.

The randomized procedure controls bFDR under only the assumption that the null signs are independent fair coin flips, given all magnitudes, the signs of the non-nulls, and even the truth statuses $(H_j)$.  
This is summarized in Proposition \ref{thm:randomized-guarantee} below, which is a special case of the result by \cite{soloff2026randomized} for integer $1/q$.
\begin{proposition}
\label{thm:randomized-guarantee}
    Assume $q=1/m$ for an integer $m>0$, and suppose that conditional on $H_{[1]},\dots,H_{[p]} \in \{0,1\}$, the sign variables $b_1,\dots,b_p \in \{0,1\}$ are such that $H_{[i]}=0$ implies $b_i \sim \textnormal{Bernoulli}(1/2)$ independently of $(b_{j})_{j \neq i}$. For the cutoff $\widetilde{R}$ defined above, we have
    \begin{align*}
        \bFDR(\widetilde{R}) := \P(H_{[\widetilde{R}]}=0, \widetilde{R}>0) \leq q.
    \end{align*}
\end{proposition}
The assumption on the null signs holds in the two-groups model given the $(H_j)$ and the magnitudes $(|W_j|)$, as well as in the knockoffs setting. 
The proof of Proposition \ref{thm:randomized-guarantee} closely follows the proof of Theorem \ref{thm-clar-control} and is deferred to Appendix~\ref{sec:proofs}.

By the above result, the randomized cutoff $\widetilde{R}$ only needs the fair coin-flip property of the signs among null statistics for its $\bFDR$ guarantee to hold, whereas the bound for the first-entry rule~\eqref{def:first-entry} needs independence between all signs and monotonicity. 
However, the randomized cutoff is also based on a random draw independent of the data, and the possible outcomes vary by at least $1/q-1$ selections (and sometimes many more; see Remark \ref{rem:monotonicity}). The variability in the randomized cutoff is less concerning if the number of selections is large relative to $1/q$. 
Otherwise, a reasonable alternative is the first-entry rule, which always picks the smallest candidate cutoff. It is deterministic but conservative, and comes at the cost of assuming monotonicity. 
An important direction for future research is thus to quantify the effect of departures from monotonicity for the deterministic procedure.

\subsection{$\ell$-values}

After variable selection, one typically would like to know for individual selections how likely each is to be false. \cite{storey2002direct} proposed the $q$-value as a per-hypothesis level of confidence, but these can overstate confidence for individual selections \citep{wadekar2026calibration,xiang2026frequentist}.
When the same idea is applied to the local-SeqStep$+$ filter, one obtains an ``$\ell$-value'', defined for a variable at rank $r$ with positive $W$-statistic as the smallest level $q$ for which the procedure run at level $q$ selects that variable.\footnote{We use the convention $\ell_r:=+\infty$ if $b_r=1$.} 
Formally, one can show
\begin{align*}
    \ell_r := \min\{q > 0 : \text{local-SeqStep$+$ selects the variable at rank $r$}\} = \max_{j \leq r} \; \min_{k \geq r} \widehat{\FDP}(j,k),
\end{align*}
since by definition, the local filter selects the variable at rank $r$ if and only if for every $j\leq r$, the standard SeqStep$+$ filter run on the tail starting from rank $j$ selects the one at rank~$r$. These $\ell$-values are nondecreasing in $r$ since increasing $r$ raises the inner minimum while enlarging the set over which the maximum is taken. 
A current technical limitation is that Theorem \ref{thm-clar-control} only applies at levels with integer valued $q^{-1}$, whereas the formula above implies each $\ell$-value is a ratio of counts (whose reciprocals are typically not integers). Extending Theorem \ref{thm-clar-control} to all $q > 0$ would be an important step towards understanding the calibration properties of these $\ell$-values. We leave this extension for future work.

\paragraph{Acknowledgements.} 
The authors thank Jake Soloff and Will Fithian for discussions in an early stage of this project that helped shape its development; in particular, we would like to acknowledge
Will Fithian for proposing the local-SeqStep$+$ filter in late 2024, and Jake Soloff for the observation that randomization could restore its bFDR bound when monotonicity does not hold, as well as in the knockoffs setting. We are also grateful to Peter McCullagh, Rina Foygel Barber, and Nikolaos Ignatiadis for helpful discussions. The authors used Claude (Anthropic) to help develop proofs, implement the numerical example for Figure \ref{fig:free-rider-sim}, and for editing the manuscript.

\appendix
\section{Appendix}
\label{sec:proofs}

\begin{proof}[Proof of Proposition \ref{prop:indep-signs}]

Conditioning first on $|W_1|,\dots,|W_p|$ and using tower property, the joint pmf of $b_{1},\dots,b_{p}$ given $|W|_{(1:p)}:= (|W|_{(1)},\dots,|W|_{(p)})$ can be expressed as follows: for any $c_1,\dots,c_p \in \{0,1\}$,
\begin{align*}
    \P(b_{1}=c_1,\dots,b_{p}=c_p \mid |W|_{(1:p)}) &= \E \big[ \P(b_{1}=c_1,\dots,b_{p}=c_p \mid |W_1|,\dots,|W_p|) \mid |W|_{(1:p)} \big] \\
    &= \E\Big[ \prod_{k=1}^p a(|W_{[k]}|)^{c_k}(1-a(|W_{[k]}|))^{1-c_k} \mid |W|_{(1:p)} \Big]
\end{align*}
where $a(w) := \P(W_i<0 \mid |W_i|=w)$, and the second equality above holds because $(|W_i|,\text{sign}(W_i))$ are independent across $i$. Since the product within the conditional expectation is a function of the order statistics of $|W_1|,\dots,|W_p|$, and since $|W_{[k]}|=|W|_{(k)}$, we conclude:
\begin{align*}
    \P(b_{1}=c_1,\dots,b_{p}=c_p \mid |W|_{(1:p)}) &= \prod_{k=1}^p a(|W|_{(k)})^{c_k}(1-a(|W|_{(k)}))^{1-c_k},
\end{align*}
from which independence and the marginal distributions follow. Since $a(w) = \frac{f(-w)}{f(-w) + f(w)}$, we have $\frac{a(w)}{1-a(w)} = \clar(w)$, which gives the stated odds.
    
\end{proof}

\begin{proof}[Proof of Lemma \ref{lem:first-entry}]
Write $K := \min\{k \geq 0: C_k > M - q^{-1}\}$. For $j \leq r$, the tail filter satisfies
$T_j \geq r$ if and only if $\widehat{\FDP}(j,k) \leq q$ for some $k \geq r$, and since
$\widehat{\FDP}(j,k) \leq q \iff 1+ N_k - N_{j-1} \leq q (P_k - P_{j-1}) \iff C_k - C_{j-1} \geq q^{-1}$, we have
\begin{align}
    \label{eq:offset-equivalence}
    T_j \geq r \text{ for all } j \leq r
    \iff \max_{k \geq r} C_k \geq \max_{0 \leq i < r} C_i + q^{-1}.
\end{align}

Suppose $r$ satisfies \eqref{eq:offset-equivalence}. Then $C_i \leq M - q^{-1}$ for all $i < r$,
so no index below $r$ achieves a higher value than $M - q^{-1}$, and hence $r \leq K$. Taking $r = R$ gives $R \leq K$.

Conversely, let $r \leq K$. By definition of $K$, $C_i \leq M - q^{-1} < M$ for all $i < r$, so
the maximum $M$ is attained at some index $k \geq r$, and
$\max_{k \geq r} C_k = M \geq \max_{i<r} C_i + q^{-1}$. Thus every $r \leq K$ satisfies
\eqref{eq:offset-equivalence}. Taking $r = K$ gives $R \geq K$, so $R = K$, and the same statement
for $r \leq R$ is the last claim of the lemma.

Finally, if $R > 0$ then $C_R > M - q^{-1} \geq C_{R-1}$, so the process increases at step $R$,
which means $b_R = 0$.
\end{proof}

\begin{lemma}
\label{lem:peak-lemma}
    Let $b \in \{0,1\}^p$, suppose $m:=q^{-1}$ is an integer, and let $C,M$ and $R$ be defined as in Lemma \ref{lem:first-entry}. Suppose $M \geq m$, and put
    \begin{align*}
        U(b) := \{i \in \{1,\dots,p\} : C_i > M-m \text{ and } C_i > C_j \text{ for all }j < i\}.
    \end{align*}
    For $i \in \{1,\dots,p\}$, let $b^{(i)}$ denote the sequence $b$ with its $i^{\th}$ coordinate set to 1. Then \textnormal{(i)} $|U(b)|=m$, \textnormal{(ii)} $b_i=0$ for every $i \in U(b)$, \textnormal{(iii)} $\min U(b) = R$, and \textnormal{(iv)} for every $i \in U(b)$, the count process of $b^{(i)}$, defined by
    \begin{align*}
        C_k' = \sum_{j=1}^k (1-b_j^{(i)}) - m\sum_{j=1}^k b_j^{(i)}, \qquad k=0,\dots,p,
    \end{align*}
    attains its maximum for the last time at $k=i-1$. In particular, by \textnormal{(ii)} and \textnormal{(iv)}, the pair $(b,i)$ is determined by $b^{(i)}$.
\end{lemma}

\begin{proof}[Proof of Lemma \ref{lem:peak-lemma}]
    \textbf{(i).} Since $m$ is an integer, the process $\{C_k\}$ is integer-valued. It starts at $C_0=0 \leq M-m$, attains the value $M$, and increases only in steps of $+1$. Therefore, it visits each of the values $M-m+1,\dots,M$, and the first visit to each is a strict running maximum, so its index belongs to $U(b)$. Conversely, every $i \in U(b)$ is the first time the process reaches its value $C_i \in \{M-m+1,\dots,M\}$, so $|U(b)|=m$.

    \textbf{(ii).} If $i \in U(b)$, then $C_i > C_{i-1}$, so the $i^{\th}$ step is $+1$ and $b_i=0$.

    \textbf{(iii).} By (i), the smallest element of $U(b)$ is the first $k$ with $C_k=M-m+1$, i.e.~the first $k$ with $C_k > M-m$,  which is $R$.

    \textbf{(iv).} Fix $i \in U(b)$. By (ii), $b_i=0$. Since $b^{(i)}$ differs from $b$ only in coordinate $i$, replacing $b_i$ by $1$ corresponds to replacing a step of $+1$ by a step of $-m$ in the count process. We thus have $C'_k = C_k$ for $k < i$ and $C_k' = C_k - (m+1)$ for $k \geq i$. In particular, $C'_{i-1}=C_{i-1}=C_i-1$. For $k < i$, the definition of $U(b)$ gives $C_k < C_i$, and since the process is integer valued,
    \begin{align*}
        C'_k = C_k \leq C_i-1 = C_{i-1}'.
    \end{align*}
    Since $C_k \leq M$ and $C_i > M-m$, we have for every $k\geq i$, 
    \begin{align*}
        C'_k = C_k - (m+1) \leq M-m-1 < C_i - 1 = C'_{i-1}.
    \end{align*}
    Hence the maximum of $C'$ is $C'_{i-1}$, and it is attained for the last time at $k=i-1$.

    Finally, $i$ is one more than the last index at which $C'$ attains its maximum, and by (ii), $b$ is obtained from $b^{(i)}$ by setting the latter's $i^{\th}$ coordinate back to 0. Hence the pair $(b,i)$ is determined by $b^{(i)}$.
\end{proof}

\begin{proof}[Proof of Corollary \ref{cor:two-groups}]
    By Proposition \ref{prop:indep-signs}, given the ordered magnitudes, the signs are independent with 
    \begin{align*}
        b_k \sim \text{Bernoulli}(a_k), \hspace{2em} a_k = \frac{\clar(|W|_{(k)})}{1+\clar(|W|_{(k)})} ,
    \end{align*}
    which is non-decreasing in $k=1,\dots,p$ when $\clar(w)$ is non-increasing in $w>0$. Since $a_k/(1-a_k) = \clar(|W|_{(k)})$ and $f>0 \Rightarrow a_k < 1$ for every $k$, Theorem \ref{thm-clar-control} applied conditionally on $|W|_{(1)},\dots,|W|_{(p)}$ gives \eqref{eq:conditional-clar-control}. 
    
    Taking expectation gives the last inequality in \eqref{eq:bfdr-control}, and $\lfdr \leq \clar$ gives the middle inequality. The first equality in \eqref{eq:bfdr-control} holds by the tower property: $(H_j,W_j)$ are independent across $j$, so
    \begin{align*}
        \P(H_{[R]}=0 , \; R>0) &= \E\big[ \P(H_{[R]}=0,\; R>0 \mid W_1,\dots,W_p) \big] \\
        &= \E\big[ \lfdr(W_{[R]}) \cdot 1\{R>0\}  \big] = \E\big[ \lfdr(|W|_{(R)}) \cdot 1\{R>0\} \big],
    \end{align*}
    since Lemma \ref{lem:first-entry} implies $W_{[R]}>0$, and $R$ is a function of $W_1,\dots,W_p$.
\end{proof}

\begin{proof}[Proof of Proposition \ref{thm:randomized-guarantee}]
    Conditioning on $b$, if $M < m$ then $\widetilde{R}=0$. If $M \geq m$, then $\widetilde{R}$ is a uniform draw from $U(b)$, which has exactly $m$ elements by Part (i) of Lemma \ref{lem:peak-lemma}. Hence,
    \begin{align*}
        \bFDR(\widetilde{R}) &= \E\Big[ \P(H_{[\widetilde{R}]}=0 , \widetilde{R}>0 \mid b) \Big] \\
        &= \E \Big[ 1\{M \geq m\} \cdot \frac{1}{m} \sum_{i \in U(b)} 1\{H_{[i]}=0\} \Big] \\
        &= q \sum_{b : M \geq m} \P(\{b\}) \cdot \#\{i \in U(b): H_{[i]}=0\}.
    \end{align*}
    For $i \in U(b)$ we have $b_i=0$ by Part (ii) of Lemma \ref{lem:peak-lemma}. Let $b^{(i)}$ denote the sequence $b$ with its $i^{\th}$ coordinate changed from 0 to 1. By assumption, if $H_{[i]}=0$, then $b_i \sim \text{Bernoulli}(1/2)$ independently of $(b_j)_{j \neq i}$. For each such $i$, we have $\P(\{b\}) = \P(\{b^{(i)}\})$, so
    \begin{align*}
        \P(\{b\}) \cdot \# \{i \in U(b): H_{[i]}=0\} = \sum_{i \in U(b): H_{[i]}=0} \P(\{b^{(i)}\}),
    \end{align*}
    and therefore
    \begin{align*}
        \bFDR(\widetilde{R}) = q \sum_{b : M \geq m} \;\sum_{i \in U(b) : H_{[i]}=0}\P(\{b^{(i)}\}) .
    \end{align*}
    As in the proof of Theorem \ref{thm-clar-control}, it remains to show that the sequences $b^{(i)}$ appearing in this sum are distinct, so that the sum of probabilities is at most 1. By Part (iv) of Lemma \ref{lem:peak-lemma}, the count process for $b^{(i)}$ attains its maximum for the last time at $i-1$ (see, for example, the gray path in Figure \ref{fig:count-process}). Hence $i$ can be read from $b^{(i)}$ as one more than its last maximizer, and $b$ is recovered by setting the $i^{\th}$ coordinate of $b^{(i)}$ back to 0. The map $(b,i)\mapsto b^{(i)}$ is therefore injective, so $\bFDR(\widetilde{R}) \leq q$.
\end{proof}

\bibliographystyle{plainnat}
\bibliography{reference}

\end{document}